\documentclass{ragtime}
\graphicspath{{./Figures/}}

\title[Near-horizon vs. environmental effects on GFs and Hawking radiation]
{On the impact of near-horizon vs. environmental effects on grey-body factors and Hawking radiation of black holes}

\author[T.~D.~Pappas]{Thomas D.~Pappas\\\\\ins{}\hspace{-0.5mm}Institute of Physics in Opava, Silesian University in Opava,\splitins[1]\hspace{-0.5mm}Bezru\v{c}ovo n\'am.~13, CZ-746\,01 Opava, Czech Republic\\\ins{}\hspace{-0.5mm}
\Email{thomas.pappas@physics.slu.cz}}

\usepackage{amsthm}
\usepackage[mathscr]{euscript}
\usepackage{times}
\usepackage{txfonts}
\usepackage{color}
\usepackage{dirtytalk}
\usepackage[T1]{fontenc}
\usepackage[utf8]{inputenc}
\usepackage[english]{babel}
\usepackage[left=17mm,right=17mm,top=12mm,bottom=12mm
]{geometry}% sets margins for the first page only.
\definecolor{DV}{RGB}{148,0,211} % DarkViolet
\definecolor{DB}{RGB}{0,0,154} % DarkBlue

\hypersetup{colorlinks=true,linkcolor=DB,citecolor=DV,urlcolor=DV}
\newcommand{\beq}{\begin{equation}}
\newcommand{\eeq}{\end{equation}}
\newcommand{\ba}{\begin{eqnarray}}
\newcommand{\ea}{\end{eqnarray}}
\newcommand{\alp}{\alpha}

\newcommand{\eps}{\epsilon}
\newcommand{\kap}{\kappa}

\providecommand{\dd}{\mathrm{d}} 
\begin{document}
\AddToHookNext{shipout/after}{\globaldefs=1
\newgeometry{left=17mm,right=17mm,top=13mm,bottom=13mm}\globaldefs=0}
%.+|+.+|+.+|+.+|+.+|+.+|+.+|+.+|+.+|+.+|+.+|+.+|+.+|+.+|+.+|+.+|+.+|+.+|+.+|+.
%.+|+.+|+.+|+.+|+.+|+.+|+.+|+.+|+.+|+.+|+.+|+.+|+.+|+.+|+.+|+.+|+.+|+.+|+.+|+.

\begin{abstract}
In this contribution, based on our previous work (\href{https://iopscience.iop.org/article/10.1088/1475-7516/2026/02/038}{JCAP 02 (2026) 038}), we investigate how localized deformations of the effective potential barrier of black holes, modeling either near-horizon modifications or far-zone environmental effects, influence their grey-body factors and Hawking radiation. We show that near-horizon effects can substantially modify the grey-body factors and the Hawking spectrum, particularly in the low-frequency regime. In contrast, far-zone deformations have a negligible impact unless their amplitude is comparable with the height of the primary black-hole barrier, corresponding to unrealistically large environmental effects. Our results highlight the different sensitivities of black-hole emission to modifications of the near-horizon geometry and its surrounding environment.
\end{abstract}

\begin{keywords}
black hole~--~grey-body factors~--~Hawking radiation
\end{keywords}

%===============================================
\section{Introduction}\label{sec:intro}
%===============================================

Grey-body factors (GFs) play a central role in black hole physics, determining the frequency-dependent probability for Hawking radiation to escape to infinity after being partially scattered by the black hole's effective potential barrier. Together with the black hole temperature, they determine the spectrum and total emission rate of Hawking radiation, see e.g.~\citep{Page:1974he,Page:1976ki,Kanti:2004nr,Konoplya:2026qql} and references therein. Their significance however extends beyond black-hole thermodynamics by providing a means of cross-validating gravitational-wave spectra in the context of modified gravity or exotic compact objects~\citep{Kyutoku:2022gbr,Oshita:2023cjz,Konoplya:2024lir,Rosato:2025byu,Pedrotti:2025upg,Malik:2024cgb,Tang:2025mkk,Lutfuoglu:2025hjy,Konoplya:2025hgp,Bolokhov:2024otn,Lutfuoglu:2025ohb}.

Although GFs have been calculated for a broad range of black hole models, including those incorporating higher-curvature corrections, exotic matter, and localized perturbations \citep{Grain:2005my,Kanti:2008eq,Konoplya:2010vz,Konoplya:2010kv,Konoplya:2019hml,Konoplya:2019ppy,Konoplya:2020cbv,Konoplya:2020jgt,Dubinsky:2024vbn,Dubinsky:2024nzo,Yuan:2025eyi,Dubinsky:2025fwv,Bonanno:2025dry,Antoniou:2025bvg,Lutfuoglu:2026zxj}, a systematic understanding of how near-horizon and far-zone modifications affect these quantities had been lacking. In particular, it was unclear how deformations localized near the event horizon compare with perturbations arising in the far-zone environment, and how these modifications translate into changes in gauge-invariant, physically measurable quantities such as the total Hawking emission rate.

In our recent work~\citep{Konoplya:2025ixm}, on which this contribution is based, we addressed this question by investigating the impact of near-horizon and far-zone deformations of the effective potential on the GFs and Hawking radiation of Schwarzschild black holes. We considered various types of localized modifications, including both positive and negative deformations (bumps and dips), and studied their dependence on the main features of the deformations namely, the amplitude, width, and position. Our analysis focuses on Maxwell and Dirac fields, since their emission is sufficient to capture the essential features of the evaporation process. The emission of gravitons is typically strongly suppressed compared to that of matter fields~\citep{Page:1976df,Page:1977um}, at least in the case of four-dimensional black holes.

We find that near-horizon deformations can substantially enhance or suppress the total emissivity, even for relatively small amplitudes, particularly at low multipole numbers. This sensitivity arises from their direct altering of the features of the main potential barrier governing wave transmission. In contrast, far-zone deformations generally produce negligible changes in the GFs and Hawking flux unless their amplitudes become unrealistically large. This suggests that typical astrophysical environments, such as accretion disks, are unlikely to significantly affect the Hawking emission spectrum.

Our results provide a systematic comparison of near-horizon and far-zone modifications and clarify the extent to which GFs and Hawking radiation can be used to probe deviations from the Schwarzschild geometry and the astrophysical environment.

The structure of this article is the following.~In Sec.~\ref{Sec:GFs_and_HR} we provide a brief overview of the computation of GFs and the corresponding Hawking radiation for electromagnetic and massless Dirac test-field perturbations. Section~\ref{Sec:Near_horizon_deformations} is devoted to the study of the impact of near-horizon deformations of the effective potential on the GFs and spectra of Hawking radiation. In Sec.~\ref{Sec:Far_zone_deformations} we turn to deformations modeling potential environmental effects and study their relative impact on the GFs and HR in comparison to the near-horizon effects. In Sec.~\ref{Sec:General_laws} we deduce general trends for the impact that the main features of the deformations have on the total emissivity of the black-hole. Finally, we summarize our findings and discuss possible extensions of our work in Sec.~\ref{Sec:Conclusions}.

%===============================================
\section{Grey-body factors and Hawking radiation}\label{Sec:GFs_and_HR}
%===============================================

Consider a general static, spherically symmetric and asymptotically flat black-hole spacetime described by the line element
\beq
\dd s^2=-f(r)\,\dd t^2+\frac{\dd r^2}{f(r)}+r^2 \left( \dd \theta^2+\sin^2\theta\,\dd \phi^2 \right)\,,
\label{eq:ds2}
\eeq
where $r_0$ denotes the radius of the outer event horizon.

We restrict our analysis to the emission of Maxwell and Dirac test fields as this is sufficient to encapsulate the basic features of the evaporation process~\citep{Page:1976df,Page:1977um}. The propagation of the electromagnetic field $A_\mu$ and the massless Dirac field $Y$ on the background~\eqref{eq:ds2} is governed respectively by the following equations
\ba
\frac{1}{\sqrt{-g}}\partial_{\mu}\left(F_{\rho\sigma}g^{\rho\nu}g^{\sigma\mu}\sqrt{-g} \right)&=&0\,,\label{eq:em_field_eq}\\
\gamma^{\alp}\left(\frac{\partial}{\partial^{\alp}}-\Gamma_{\alp}
\right)Y&=&0\label{eq:Dirac_field_eq}\,,
\ea
where the electromagnetic tensor is given by $F_{\mu\nu}=\partial_{\mu}A_{\nu}-\partial_{\nu}A_{\mu}$, gamma matrices in curved space-time are denoted by $\gamma^{\alp}$, and $\Gamma_{\alp}$ are spin connections in the tetrad formalism. After a separation of variables and in terms of the tortoise coordinate $\dd r_*/\dd r=f^{-1}(r)$, the equations~\eqref{eq:em_field_eq} and~\eqref{eq:Dirac_field_eq}, can be recast to the Schr\"odinger-like form
\beq
\frac{\dd^2 \Psi}{\dd r_*^2} +\left[\omega^2-V(r) \right] \Psi=0\,.
\label{eq:wave_eq}
\eeq
For the electromagnetic field, the effective potential in~\eqref{eq:wave_eq} is given by
\beq
V_{em}(r)=f(r)\frac{l (l+1)}{r^2}\,,
\label{eq:Veff_em}
\eeq
where the multipole number takes the values $l=1,2,3,\ldots$. For the Dirac field, there exist two isospectral potentials given by
\beq
V_{\pm}(r)=\frac{f(r) }{r^2}\left(l+\frac{1}{2} \right)^2\pm \left(l+\frac{1}{2} \right) \frac{\dd}{\dd r_*}\frac{\sqrt{f(r)}}{r}\,,
\label{eq:Veff_Dirac}
\eeq
where now, the fermionic multipole number takes the values $l=1/2,3/2,$ $5/2,\ldots$ Due to isospectrality we consider only $V_{+}(r)$ for our analysis.

Both near the event horizon $(r_*\to-\infty)$ and at spatial infinity  $(r_*\to+\infty)$, the effective potentials~\eqref{eq:Veff_em}, and~\eqref{eq:Veff_Dirac} vanish, and as such, we may write the general approximate solutions to the Schr\"odinger-like equation respectively as
\beq
\Psi_0=B^{in}_0 e^{-i\omega r_*}+B^{out}_0 e^{i\omega r_*}\,,
\label{eq:Psi_0}
\eeq
and
\beq
\Psi_\infty=B^{in}_\infty e^{-i\omega r_*}+B^{out}_\infty e^{i\omega r_*}\,.
\label{eq:Psi_c}
\eeq
The quantities $B^{in}_{(0,\infty)}$ and $B^{out}_{(0,\infty)}$ correspond to the amplitudes for in-going and out-going waves respectively when $\omega>0$.

The accurate determination of the GFs requires the numerical integration of the Schr\"odinger-like equation~\eqref{eq:wave_eq}, subject to boundary conditions corresponding to purely in-going modes at the black-hole horizon (i.e.~$B^{out}_{0}=0$) and allowing for both in-going and out-going modes at spatial infinity. By comparing the numerical solution for a given value of $\omega>0$, with~\eqref{eq:Psi_c}, one can determine the values for the amplitudes $B^{(in,out)}_{\infty}$ and obtain the corresponding value for the GF at the said frequency via
\beq
|A|^2\equiv1-\left| \frac{B^{out}_\infty}{B^{in}_\infty} \right|^2\,.
\eeq
For details on the numerical integration method that allowed us to determine the GFs with sufficiently high precision that was necessary for the purposes of this work, the interested reader is directed to~\citep{Konoplya:2025ixm} and references therein.

Once the GFs have been determined, the differential energy emission rate (EER) and total emissivity for Hawking radiation~\citep{Hawking:1975vcx} can be obtained respectively via the formulas
\ba
\frac{\dd^2E}{\dd t\,\dd\omega}=\sum_{l}\frac{N_l |A_l|^2}{2\pi}\frac{\omega}{e^{\omega/T_H}\pm1}\,,\label{eq:EER_def}\\
\frac{\dd E}{\dd t}=\sum_{l}\int{}\frac{N_l |A_l|^2}{2\pi}\frac{\omega}{e^{\omega/T_H}\pm1}\dd \omega\,.
\label{eq:totEER_def}
\ea
In the above, $|A_l|^2$ is the GF for the multipole number $l$, for the electromagnetic field, the multiplicity of states is given by $N_l=2(2l+1)$ and the sign in the denominator is $-$, while for the Dirac field $N_l=36(l+1/2)$~(see e.g.~\citep{Bolokhov:2024voa}), and the sign in the denominator is $+$. The Hawking temperature $T_H$ in~\eqref{eq:EER_def}-\eqref{eq:totEER_def} can be determined in terms of the surface gravity of the BH via~\citep{York:1984wp}
\beq
T_H=\lim_{r\to r_0}\frac{|f'(r)|}{4 \pi}\,.
\label{eq:T_H}
\eeq

For the purposes of our analysis, in order to simulate strong-gravity deviations from GR near the event horizon and effects from the astrophysical environment of the BH in a model-agnostic way, we introduce localized Gaussian deformations of the effective potential of the following form~\citep{Konoplya:2025ixm}
\beq
\delta V(r) = \alpha \, \frac{f(r)}{\eps+f(r)} e^{-(r-r_m)^2/\kap}\,.
\label{eq:Gaussian_bump_eps}
\eeq
where $\eps=10^{-10}$ has been kept fixed throughout our analysis. The main features of the deformations, namely location, amplitude and width are determined respectively by the parameters $r_m$, $\alpha$ and $\kappa$ in~\eqref{eq:Gaussian_bump_eps}.

For the remainder of the article, we consider the Schwarzschild black hole of mass $M$ for our gravitational background, where
\beq
f(r)=1-\frac{2M}{r}=1-\frac{r_0}{r}\,,
\eeq
and we work in units of the event-horizon radius, namely $r_0=1$.

%===============================================
\section{Near-horizon deformations}\label{Sec:Near_horizon_deformations}
%===============================================

In contrast to environmental or ``far-zone'' effects which are constrained by current observations, the near-horizon deformations are not, neither in the gravitational nor in the electromagnetic spectrum. In fact, most observational constraints apply to the geometry near the peak of the effective potential or around the innermost stable circular orbit. This allows one to be more flexible with the range of parameters considered for the near-horizon deformations as long as they do not affect significantly the main peak of the effective potential.

Throughout our analysis, we will consider deformations with both positive and negative amplitudes corresponding respectively to ``bumps'' and ``dips'' (or negative bumps) of the effective potential. According to a simple environmental model that involves a modified mass function, one may interpret positive bumps as being associated with phantom matter while dips with ordinary matter~\citep{Konoplya:2018yrp}.

\begin{figure}[h!]
\begin{center}
\includegraphics[width=0.32\linewidth]{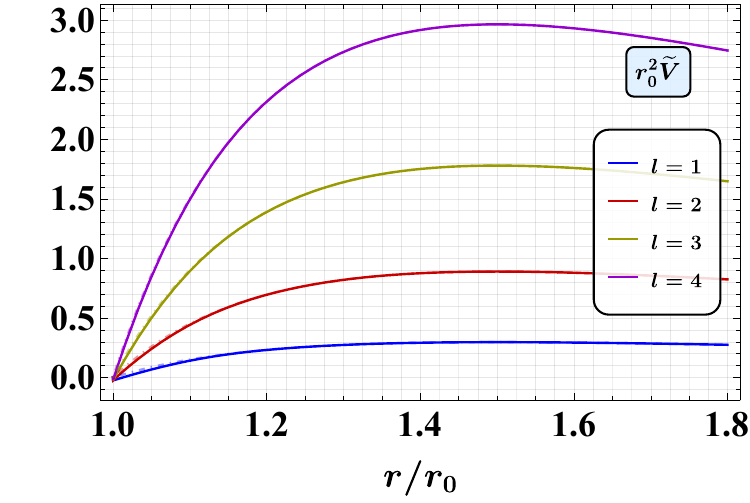}
\includegraphics[width=0.32\linewidth]{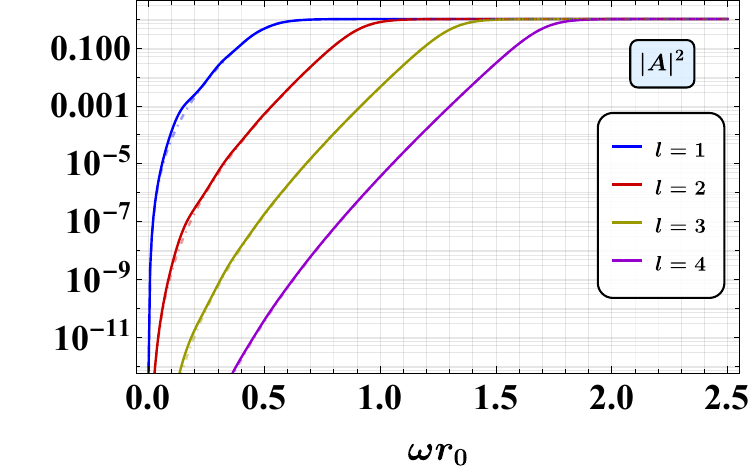}
\includegraphics[width=0.34\linewidth]{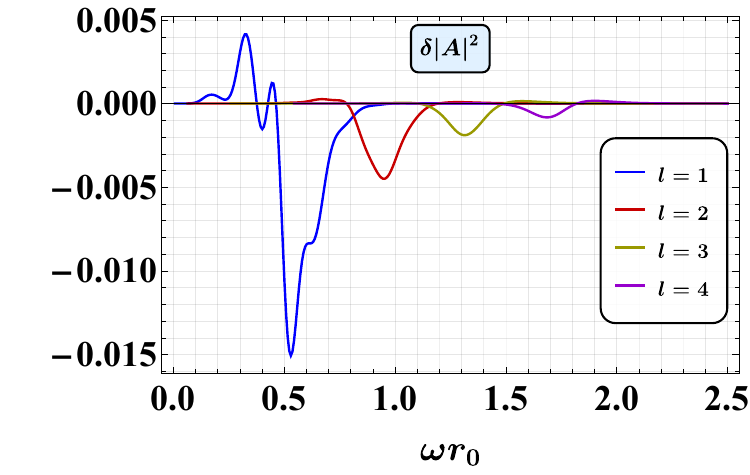}
\includegraphics[width=0.32\linewidth]{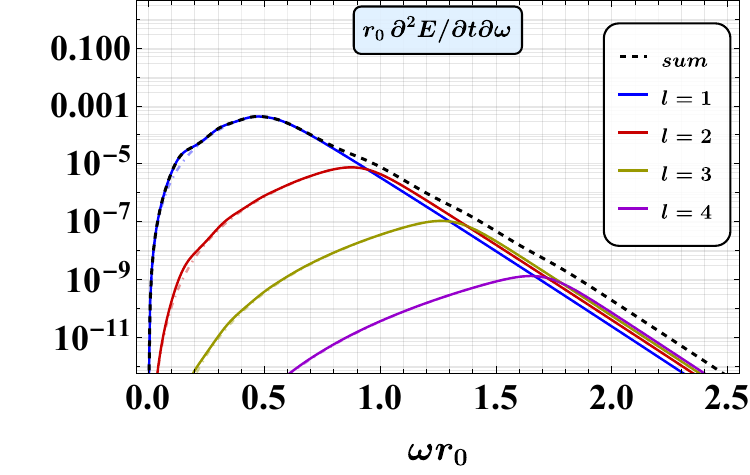}
\includegraphics[width=0.32\linewidth]{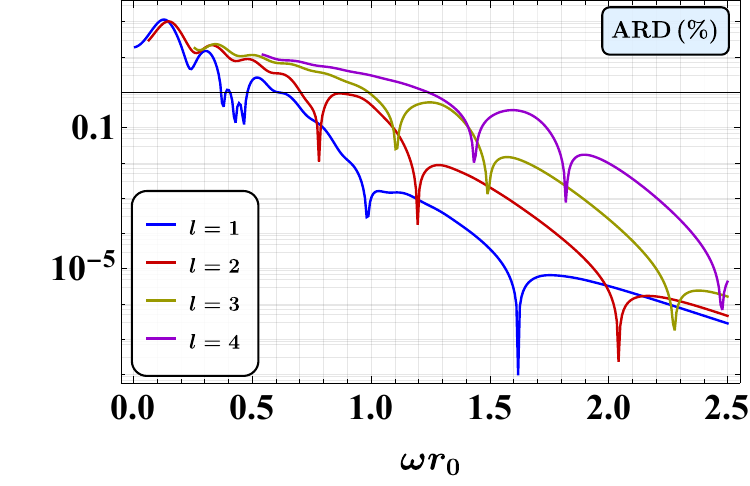}
\includegraphics[width=0.34\linewidth]{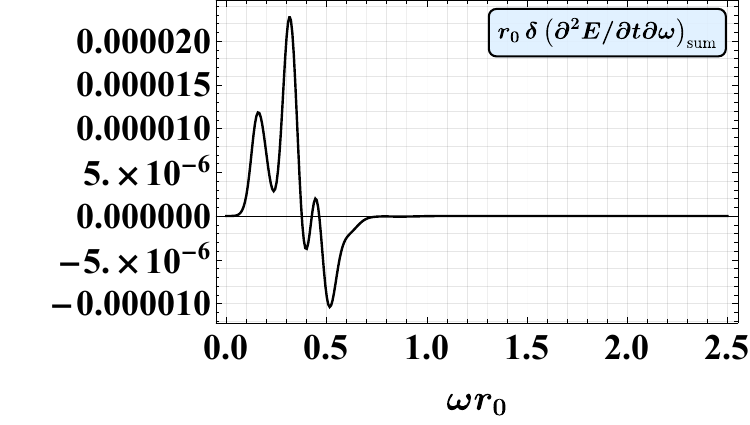}
\caption{\emph{Top left:} Deformation of the electromagnetic effective potential~\eqref{eq:Veff_em} by the Gaussian dip~\eqref{eq:Gaussian_bump_eps} with parameters $(\alp,r_m,\kappa)=(-0.025,1.001,0.01)$, for the first 4 multipole numbers (colored solid curves). In all panels, dashed curves of the same color correspond to the no-bump limits.~\emph{Top middle:} Grey-body factors (GFs).~\emph{Top right}: Difference between the GFs and their no-bump limits.~\emph{Bottom left:} Differential energy-emission rates (EERs), along with their sum (black-dashed curve).~\emph{Bottom middle:} Percentage of absolute relative difference of the EERs from their no-bump limits.~\emph{Bottom right:} Difference between the sum of EERs and their no-bump limit.~The total emissivity of the black hole in the electromagnetic channel is enhanced by $\sim 1.2899 \%$.}
\label{fig:[A0025_rm1001_k0001]}
\end{center}
\end{figure}

As an illustrative example for the impact of near-horizon effects on the GFs and the power spectra of Hawking radiation, we consider the effective potential for electromagnetic perturbations with a dip of relatively small amplitude (corresponding to approximately $10\,\%$ of the main peak of the dominant-mode $l=1$ effective potential) as shown in Fig.~\ref{fig:[A0025_rm1001_k0001]}.

%%%%%%%%%%%%%%%%%%%%%%%%%%%%%%%%%%%%%%%%%%%%%%%%%%%%%%%%%%
%%%%%%%%%%%%%%%%%%%%%%%%%%%%%%%%%%%%%%%%%%%%%%%%%%%%%%%%%%

Notice in the top-left panel of Fig.~\ref{fig:[A0025_rm1001_k0001]}, that the deformation is barely visible for the $l=1$ case and it becomes entirely negligible for higher multipoles (top-left panel). The corresponding GFs for the first four multipole numbers are given in the top-middle panel and their difference from the corresponding Schwarzschild-limit values (i.e. in the absence of deformations in the effective potential) can be seen on the top-right panel. The deviations from Schwarzschild in the GFs is of the order of only a few percent for the dominant mode and drops to a fraction of percent for $l\geqslant2$.

In response to the above changes in the GFs, the differential energy emission rate (EER) per unit frequency~\eqref{eq:EER_def}, only exhibits a mild modification of the order of one percent at frequencies corresponding to its peak (see bottom panels in Fig.~\ref{fig:[A0025_rm1001_k0001]}). However, at very low frequencies $\omega r_0 \ll 1$ the EER exhibits modifications of the order of tens of percent. At the same time we observe an  enhancement of the emission at low frequencies and a suppression at larger frequencies (bottom-right panel). As a result, the total energy emission rate~\eqref{eq:totEER_def} gets only mildly modified from the Schwarzschild limit being enhanced by approximately one percent.

The response of the Dirac channel to deformations, exhibits similar general traits as the ones illustrated in Fig.~\ref{fig:[A0025_rm1001_k0001]} for the electromagnetic sector. However, the specific details and type of response of the emission for each channel depends on the main features of the deformation (height, location and width). As we will discuss in Sec.~\ref{Sec:General_laws}, it is not uncommon for the type of response to the same localized deformation to be opposite in the two channels. The interested reader, is directed to the main article~\citep{Konoplya:2025ixm} for further examples with in-depth analyses along the lines of Fig.~\ref{fig:[A0025_rm1001_k0001]} involving near-horizon deformations of the effective potentials with different values of the deformation parameters.

%===============================================
\section{Deformations due to environment}\label{Sec:Far_zone_deformations}
%===============================================

As already mentioned, environmental deformations are subject to several constraints such as the requirement that the spacetime must reproduce the well-tested post-Newtonian behavior at sufficiently large distances from the black hole. Moreover, the masses of typical astrophysical environments of black holes, such as accretion disks, are known to be far less massive than the black hole itself, contributing at most about $10^{-6}$ to $10^{-7}$ of the BH mass, and furthermore the environments are spread out in regions exceeding the size of the BH by several orders of magnitude~\citep{Abramowicz:2011xu}.

\begin{figure}[h!]
\begin{center}
\includegraphics[width=0.32\linewidth]{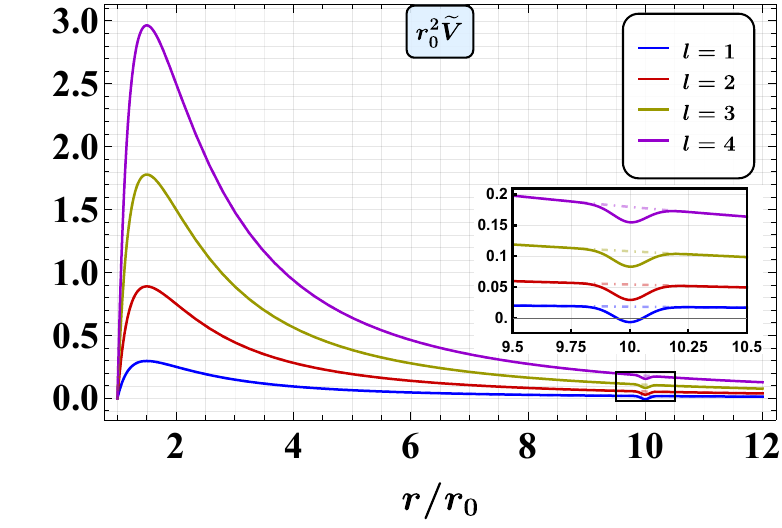}
\includegraphics[width=0.32\linewidth]{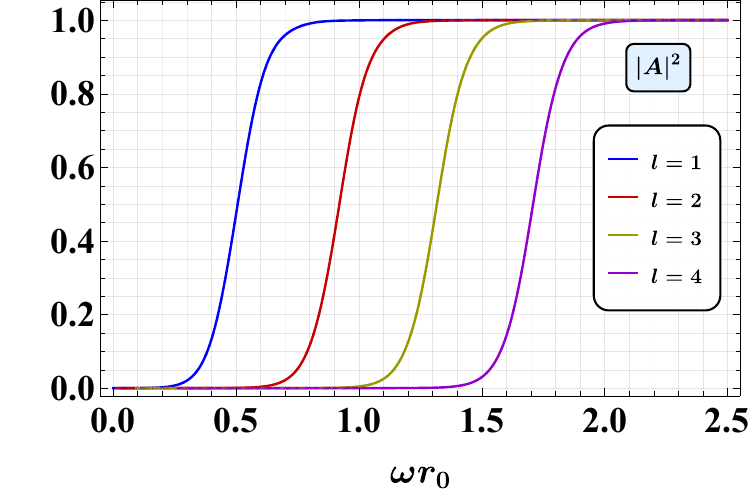}
\includegraphics[width=0.34\linewidth]{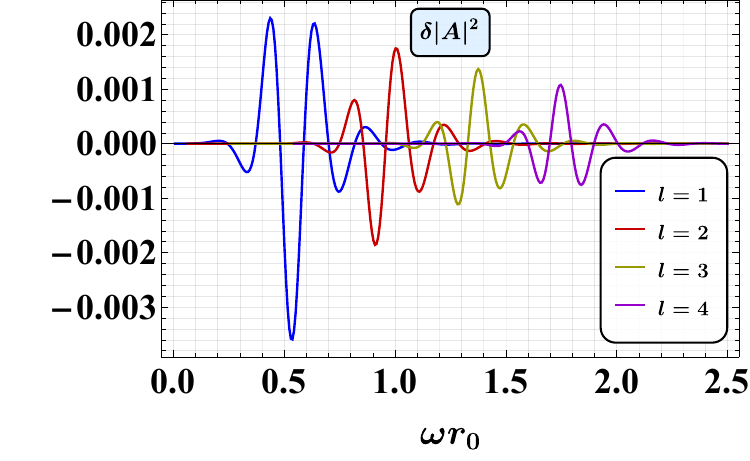}
\includegraphics[width=0.32\linewidth]{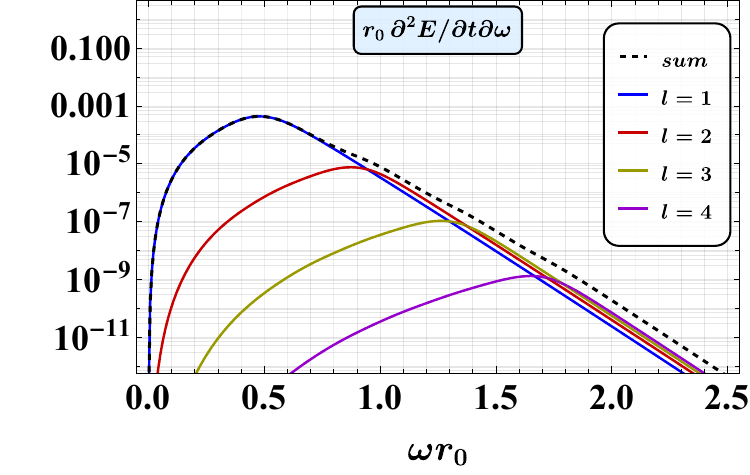}
\includegraphics[width=0.32\linewidth]{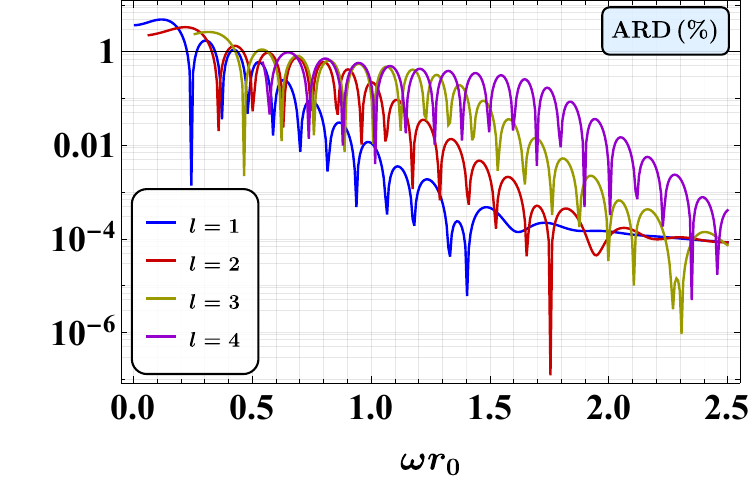}
\includegraphics[width=0.34\linewidth]{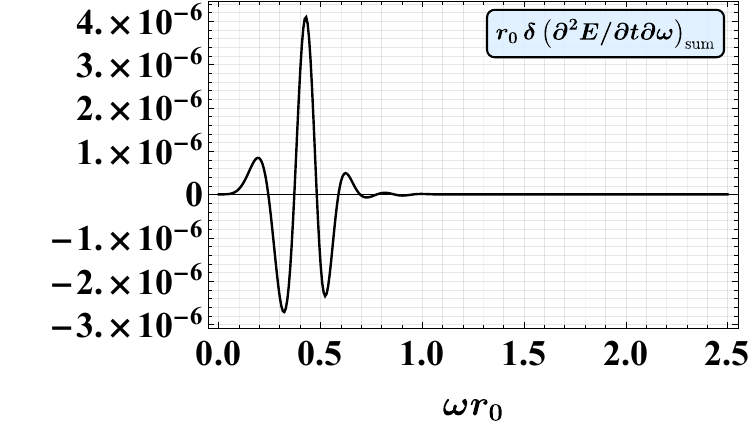}
\caption{When the effective potential~\eqref{eq:Veff_em} is deformed by a Gaussian dip~\eqref{eq:Gaussian_bump_eps} with parameters $(\alp,r_m,\kappa)=(-0.025,10,0.01)$, the total emissivity of the black hole in the electromagnetic channel is enhanced by $\sim 0.01679 \%$. For details on the contents of the panels, see caption of Fig.~\ref{fig:[A0025_rm1001_k0001]}. The inlaid plot in the top-left panel provides a magnified view of the region indicated by the black rectangle in the main plot.}
\label{fig:[A-0025_rm10_k001]}
\end{center}
\end{figure}

Consequently, far-zone deformations of the effective potentials modeling such environments would have extremely small amplitudes (5 to 6 orders of magnitude less than the main peak) and extremely large width parameter $\kappa$. However, in order to be able to observe any noticeable deviations due to these deformations, one would have to consider unrealistic values for these parameters. On the other hand, for standard thin accretion disk models, the effective center of mass of the disk lies at around $r\sim 10$-$50\,M$ for a black hole of mass~$M$~\citep{Novikov:1973kta,Page:1974he}. Thus, choosing the location of the far-zone deformation at values around $r_m=10\,r_0$, as in the example of Fig.~\ref{fig:[A-0025_rm10_k001]} corresponds to a reasonable illustration of environmental effects.

%%%%%%%%%%%%%%%%%%%%%%%%%%%%%%%%%%%%%%%%%%%%%%%%%%%%%%%%%%
%%%%%%%%%%%%%%%%%%%%%%%%%%%%%%%%%%%%%%%%%%%%%%%%%%%%%%%%%%

Notice that we have once again considered the electromagnetic channel of emission to demonstrate the impact of far-zone effects and we ensured that both the amplitude and width parameters for the far-zone deformation in Fig.~\ref{fig:[A-0025_rm10_k001]} have the same values as in Fig.~\ref{fig:[A0025_rm1001_k0001]}. As such, one is able to easily compare the relative impact of the same deformation when it is located in the near-zone and far-zone regimes. We observe that a deformation with the same amplitude of $\alpha=-0.025$ as in the previous near-horizon example, when located in the far zone leads to an enhancement of the total energy emission rate of about $\sim 0.01679\,\%$, which is two orders of magnitude smaller that the corresponding near-horizon effect.

The interested reader is once again directed to the main article~\citep{Konoplya:2025ixm} for further examples of far-zone deformations with different locations, widths and amplitudes and for both the electromagnetic and Dirac channels of emission. In the remaining sections, we focus only on the deviation of the total energy emission rate from its Schwarzschild limit in order to derive general trends regarding the impact of the various deformations on the emission.

%===============================================
\section{General laws for the total emissivity}\label{Sec:General_laws}
%===============================================

Even though the derivation of a general law governing the impact that the bump parameters, amplitude ($\alpha$), location ($r_m$), and width ($\kappa$), have on the total energy emission rate is an unfeasible task, we can nevertheless derive some general trends at least in some limiting regimes, such as when the height and width of the deformation are small or when the bump is located far from the black hole. In the following sections we study such general trends for each one of the aforementioned main features of the localized deformations, both for the electromagnetic and Dirac channels of emission.

%----------------
\subsection{Variations of the height of the deformation}
\label{Sec:Variations_of_height}
%----------------

In this section, we study the impact that the amplitude of the localized deformations of the effective potentials has on the total emissivity of the black hole by varying the value of the parameter $\alpha\,r_0^{2}$ while keeping the width $\kappa\,r_0^{-2}$ and location $r_m\,r_0^{-1}$ parameters fixed. This is possible due to our particular definition~\eqref{eq:Gaussian_bump_eps} for the Gaussian deformation that allows for the parameters of the localized bumps and dips to be varied independently (see e.g. Fig.~1 in~\citep{Konoplya:2025ixm}).

\begin{figure}[h!]
\begin{center}
\includegraphics[width=0.48\linewidth]{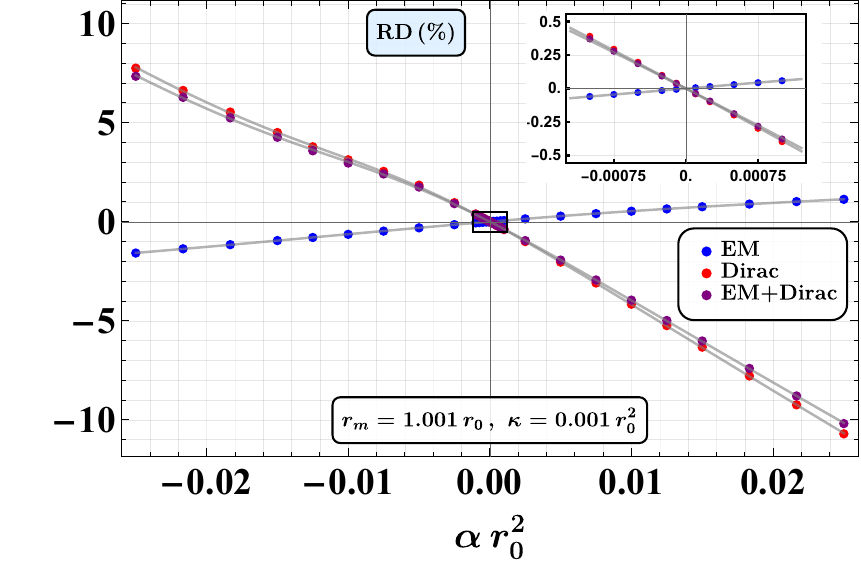}
\includegraphics[width=0.50\linewidth]{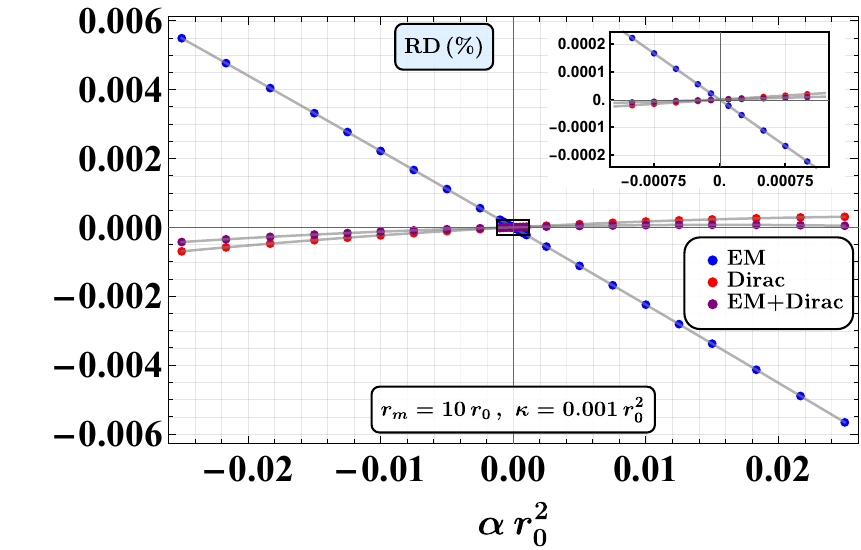}
\caption{Relative difference between the total emissivity $r_0^2 \dd E/ \dd t$ and its Schwarzschild limit, in the case of localized deformations~\eqref{eq:Gaussian_bump_eps} near the event horizon (left panels), and in the far zone (right panels). The extremal values of $\alp\,r_0^2=\pm0.025$ correspond to approximately $10\%$ of the main peak heights. The inlaid plots provide a magnified view of the region near the origin, as indicated by the black rectangles in the main plots.}
\label{fig:TotalEER_RD_alp}
\end{center}
\end{figure}

The main findings are presented in Fig.~\ref{fig:TotalEER_RD_alp} where we plot the percentage of relative difference for the total emissivity from its Schwarzschild values in the case of electromagnetic, Dirac, and combined channels of emission.
%%%%%%%%%%%%%%%%%%%%%%%%%%%%%%%%%%%%%%%%%%%%%%%%%%%%%%%%%%
%%%%%%%%%%%%%%%%%%%%%%%%%%%%%%%%%%%%%%%%%%%%%%%%%%%%%%%%%%
For the data presented in Fig.~\ref{fig:TotalEER_RD_alp}, we have considered values for the height parameter of the localized deformations which are not large relative to the main peak of the effective potentials for the dominant modes of each type of perturbation namely $V_0\simeq 0.296\,r_0^{-2}$ for electromagnetic and $V_0\simeq 0.187\,r_0^{-2}$ for Dirac test fields. As such, the maximum values for the variation of $|\alpha\,r_0^{2}|$ that we considered in our analysis are at most of the order of approximately $10\,\%$ of $V_0\, r_0^2$.

We find that in the bosonic sector, near-horizon deformations suppress the emission when the amplitude is negative, $\alpha\,r_0^{2}<0$ (dip) and enhance the emission when $\alpha\,r_0^{2}>0$ (bump). The opposite response is observed for the fermionic sector. Notice that, in all cases, the combined energy emission rate from both channels closely follows the fermionic sector as a consequence of the fact that the black hole emits fermions with approximately one order of magnitude more power relative to bosons.

For both near-horizon and far-zone deformations, a linear dependence of the response of the total emissivity on the amplitude of the deformations is evident. This linearity is not necessarily limited only to very small amplitudes relative to the main peak height but in some cases extends even to values of $|\alpha\,r_0^{2}|$ of the order of $10\,\%$ of the main peak.

\begin{figure}[h!]
	\begin{center}
		\includegraphics[width=0.49\linewidth]{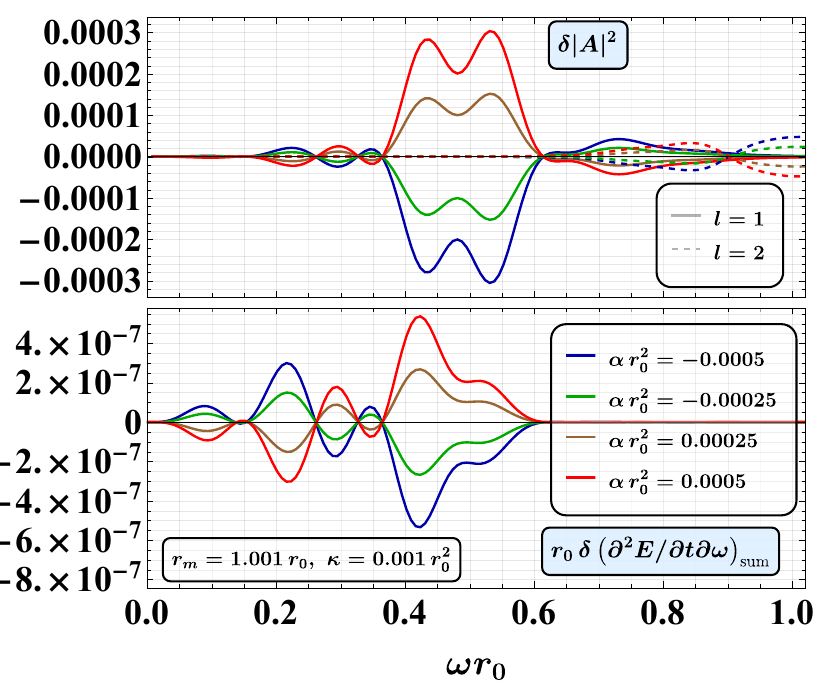}
		\includegraphics[width=0.49\linewidth]{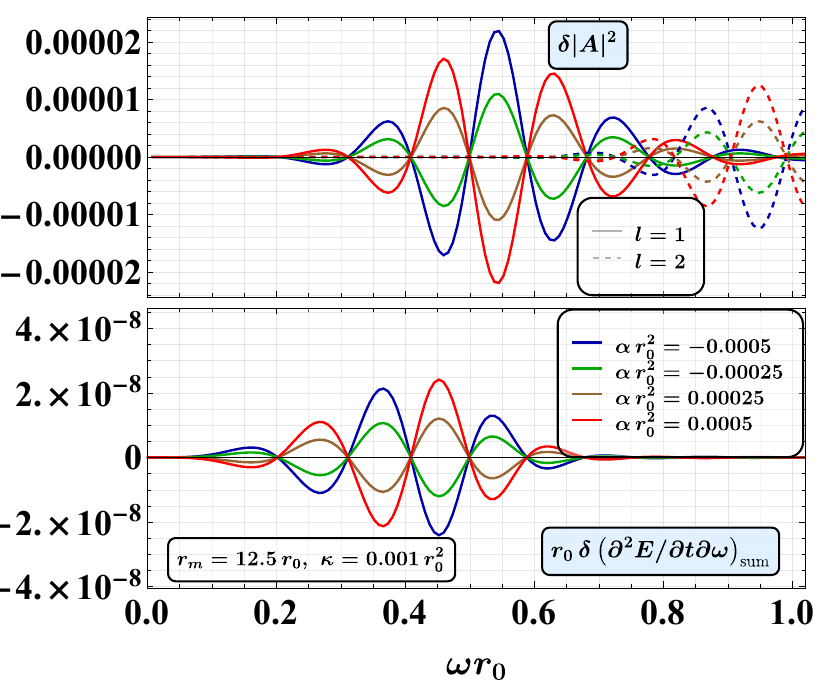}
		\caption{The effect of the amplitude of the deformation~\eqref{eq:Gaussian_bump_eps} for the bosonic channel of emission. Top panels: The difference between the GFs in the presence of deformations and their Schwarzschild limit, for the first (solid curves) and second (dashed curves) multipole number. Bottom panels: The corresponding difference in the sum of the energy emission rates for the first four multipole numbers. Left and right panels correspond to near-horizon and far-zone deformations respectively.}
		\label{fig:DeltaGFandEER_alpha_variations}
	\end{center}
\end{figure}

To better understand the linear-law dependence on the amplitude of the deformations, in Fig.~\ref{fig:DeltaGFandEER_alpha_variations} we provide the frequency profiles for the changes in the GFs and the power-spectra relative to the Schwarzschild limit.
%%%%%%%%%%%%%%%%%%%%%%%%%%%%%%%%%%%%%%%%%%%%%%%%%%%%%%%%%%
%%%%%%%%%%%%%%%%%%%%%%%%%%%%%%%%%%%%%%%%%%%%%%%%%%%%%%%%%%
Similar results emerge in the fermionic channel of emission. In Fig.~\ref{fig:DeltaGFandEER_alpha_variations} one can see that a doubling in the amplitude $|\alpha\,r_0^{2}|$ doubles the change in the GFs and consequently to the power spectra. It is also evident that the largest deviations from Schwarzschild emerge around the frequencies of the main peak of the potential namely around $\omega\,r_0\simeq0.5$.

An important distinction between the near-horizon and far-zone responses is the near periodic response of the power spectra for far-zone effects, as can be seen on the right panels of Fig.~\ref{fig:DeltaGFandEER_alpha_variations} relative to the more irregular response of the near-horizon ones on the left panels. This results to a total energy emission shift that is very small due to cancellations in the far-zone. Thus, this feature provides a deeper understanding for the milder response to far-zone effects relative to the near-horizon ones as is evident in Fig.~\ref{fig:TotalEER_RD_alp}.

%----------------
\subsection{Variations of the location of the deformation}
\label{Sec:Variations_of_location}
%----------------

\begin{figure}[h!]
\begin{center}
\includegraphics[width=0.49\linewidth]{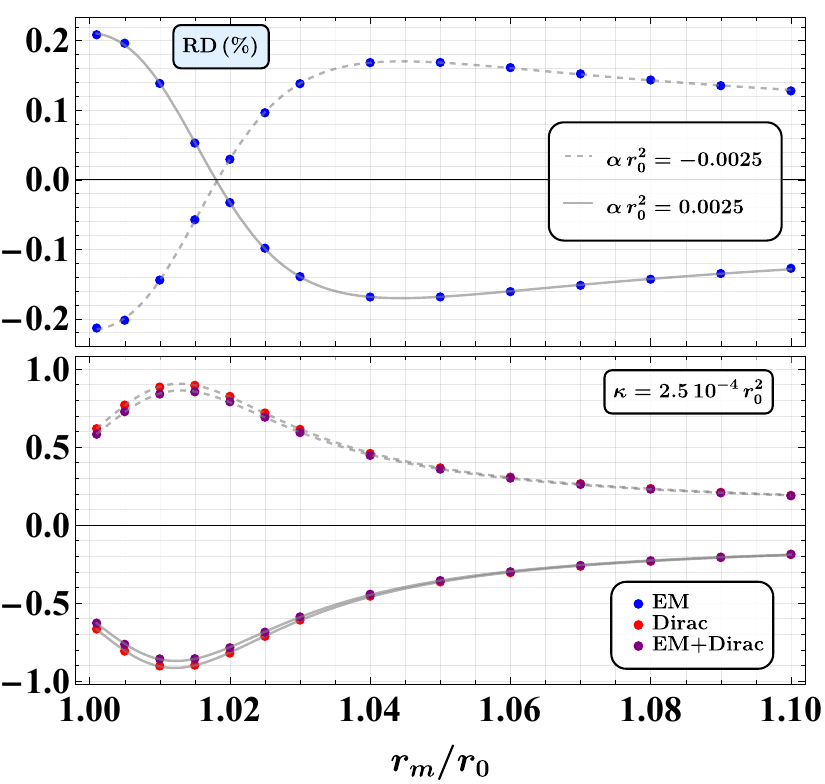}
\includegraphics[width=0.50\linewidth]{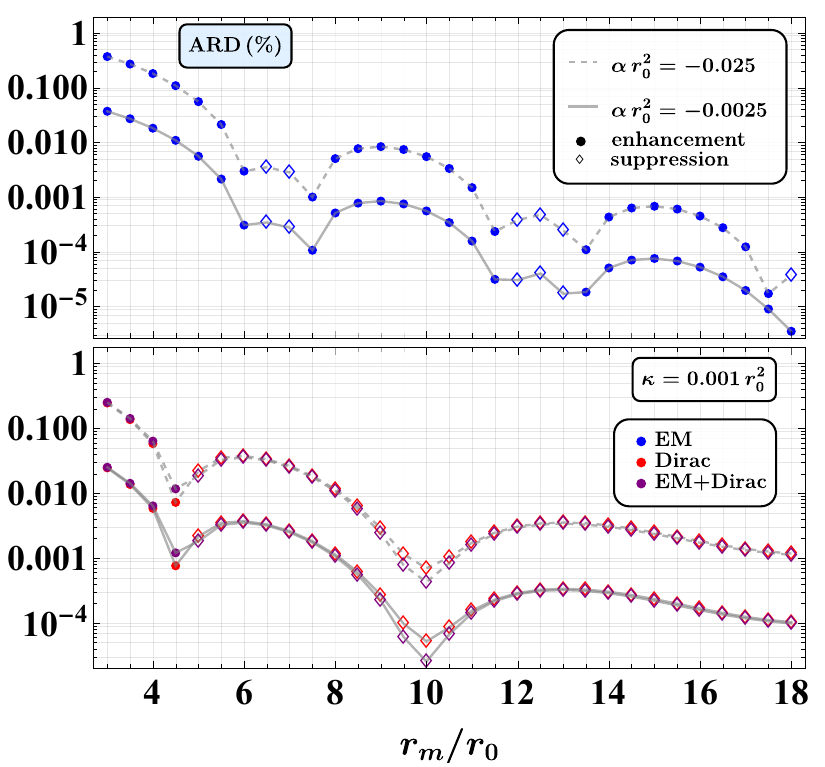}
\caption{Relative,~and absolute relative difference between the total emissivity $r_0^2 \dd E/ \dd t$ in the case of localized deformations~\eqref{eq:Gaussian_bump_eps} and its Schwarzschild limit, demonstrating the impact of the location of the deformations on the emission. Left and right panels correspond to near-horizon and far-zone deformations respectively.}
\label{fig:TotalEER_ARD_rm}
\end{center}
\end{figure}

To study the effect that the location of the deformations has on the emissivity we fix the width ($\kappa\,r_0^{-2}$) and height parameter ($\alpha\,r_0^{2}$) of the deformation~\eqref{eq:Gaussian_bump_eps} and vary the location parameter $r_m/r_0$, see Fig.~\ref{fig:TotalEER_ARD_rm}.
%%%%%%%%%%%%%%%%%%%%%%%%%%%%%%%%%%%%%%%%%%%%%%%%%%%%%%%%%%
%%%%%%%%%%%%%%%%%%%%%%%%%%%%%%%%%%%%%%%%%%%%%%%%%%%%%%%%%%

For the near-horizon deformations in order to ensure that the deformations do not impact the main peak of the effective potentials, we consider a small value for the width parameter $\kappa\,r_0^{-2}$ and restrict the range of values for the location parameter to be very near the event horizon with a maximum value of $r_m =1.1\,r_0$. For reference, the locations of the main peaks for the dominant modes are $r_p\simeq 1.21\,r_0$ for the Dirac and $r_p= 1.5\,r_0$ for the electromagnetic test fields.

For the near-horizon regime, in the left panels of Fig.~\ref{fig:TotalEER_ARD_rm}, we see that when the amplitude of the deformations is approximately $1\,\%$ of the main peak, the location of the deformation plays an important role in the type of response. In the bosonic sector we see that, for example, a positive bump enhances the emission when it is located very near the event horizon. As the location of the deformation increases, the enhancement of the emission reduces. At some critical radius ($r_m\simeq 1.018\,r_0$)\footnote{This value of the critical radius can be obtained via the fitting functions for the numerical data~\citep{Konoplya:2025ixm}.} the emission is the same as in the Schwarzschild limit, due to the exact cancellation of the various contributions as shown in Fig.~\ref{fig:DeltaGFandEER_alpha_variations}. For larger values of $r_m/r_0$ the response turns to a suppression of the emission. On the other hand, for the fermionic sector no critical radius exists since the type of response depends only on the sign of the amplitude of deformations. In any case, and in agreement with the findings presented in Fig.~\ref{fig:TotalEER_RD_alp}, we observe that the inversion of the sign for the amplitude of the deformations results in an inversion of the response in both channels of emission.

In the far-zone, as can be seen on the right panels of Fig.~\ref{fig:TotalEER_ARD_rm}, the response strongly depends on the location of the deformation with ``zones of enhancement'' and ``zones of suppression'' emerging for the bosonic sector. For both the fermionic and bosonic channels we observe that when the deformations have negative amplitudes and are located near ISCO, the response in both channels is that of enhancement of the emission. This can be interpreted via the lowering of the tail of the potential barrier due to the dips. Notice also that in contrast to the near-horizon deformations where the differences from the Schwarzschild limit become milder as $r_m/r_0$ moves closer to the main peak, the opposite effect is observed for the far-zone deformations. Consequently, based on this observation one may conclude that the near-horizon geometry is a more important factor for the deviations from Schwarzschild than the mere distance of the deformation from the main peak.

%----------------
\subsection{Variations of the width of the deformation}
\label{Sec:Variations_of_width}
%----------------

\begin{figure}[h!]
\begin{center}
\includegraphics[width=0.47\linewidth]{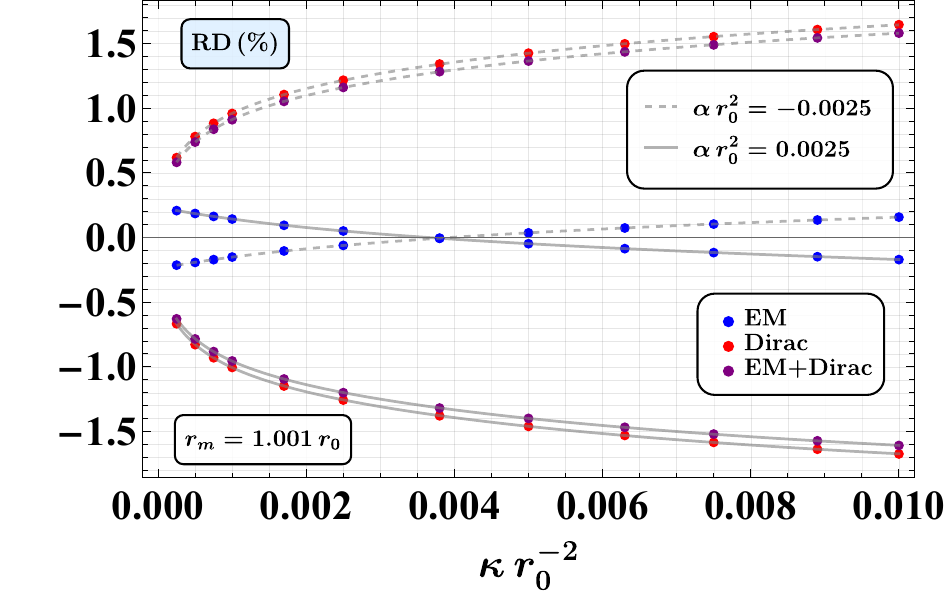}
\includegraphics[width=0.51\linewidth]{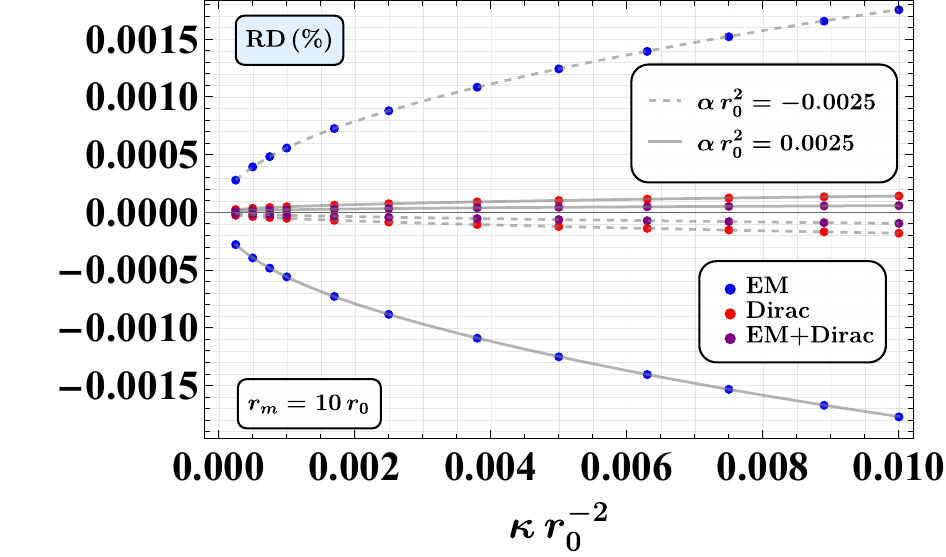}
\caption{Relative difference between the total emissivity $r_0^2 \dd E/ \dd t$ in the case of localized deformations~\eqref{eq:Gaussian_bump_eps} and its Schwarzschild limit, demonstrating the impact of the width of the deformations on the emission.}
\label{fig:TotalEER_RD_kap}
\end{center}
\end{figure}

Finally, we turn to the study of the impact of the width of the deformations on the emissivity of the black hole. For our analysis, we have once again fixed the height and location of the deformations to such values that do not affect the main peak of the effective potentials as we vary the thickness parameter. To achieve this, for the near-horizon deformations we considered amplitudes of the order of $1\,\%$ of the main peak and restricted the width parameter to a maximum value of $\kappa\,r_0^{-2}=0.01$, see Fig.~\ref{fig:TotalEER_RD_kap}.
%%%%%%%%%%%%%%%%%%%%%%%%%%%%%%%%%%%%%%%%%%%%%%%%%%%%%%%%%%
%%%%%%%%%%%%%%%%%%%%%%%%%%%%%%%%%%%%%%%%%%%%%%%%%%%%%%%%%%

 We find that when the deformations are very sharply localized near the event horizon, the response is opposite for the two channels of emission. Once again, the bosonic channel exhibits a more intricate response with a critical width value, corresponding to $\kappa\,r_0^{-2}\simeq0.0037$, after which, the type of response is reversed and it matches the type of response in the fermionic sector. So, we may conclude that for sufficiently broad deformations which do not affect the main peak significantly, both channels of emission respond in the same way to the deformations.
 
 For the far-zone effects, in the right panel of Fig.~\ref{fig:TotalEER_RD_kap}, we observe that deviations from the Schwarzschild-limit values grow monotonically with the width of the deformation for both channels of emission. For a given type of deformation (bump or dip) the response is opposite in the two channels with the emission of bosons being enhanced when $\alpha\,r_0^2<0$ and suppressed when $\alpha\,r_0^2>0$.

%===============================================
\section{Conclusions}\label{Sec:Conclusions}
%===============================================

In this work, we have investigated how localized deformations of the effective potential around a Schwarzschild black hole affect grey-body factors (GFs) and the associated Hawking radiation. By considering both near-horizon and far-zone modifications, modeled through localized bumps and dips, we have examined how deviations from the Schwarzschild geometry and environmental effects influence the transmission of radiation for Maxwell and Dirac fields.

Our results show that the impact of such deformations depends strongly on their location, width and amplitude. Near-horizon modifications can produce substantial changes in the GFs, particularly at low frequencies and for the lowest multipole numbers, leading to potentially significant enhancements or suppressions of the total Hawking emission rate. In contrast, far-zone deformations have a largely negligible influence unless their amplitudes become unrealistically large. This suggests that typical astrophysical environments, such as accretion disks, are unlikely to produce appreciable modifications to the Hawking flux.

Even though general analytic laws governing the response of the emission to the main features of the deformations are difficult to formulate, our results provide empirical trends that can serve as useful guidelines. Furthermore they highlight the importance of distinguishing between modifications of the near-horizon geometry and perturbations arising from the surrounding environment when studying black hole emission. In particular, they demonstrate that GFs and Hawking radiation provide complementary probes of the spacetime outside the event horizon, with the former encoding the frequency-dependent transmission properties and the latter reflecting their integrated effect on the emitted spectrum.

Several extensions of this work are possible. An interesting direction would be to consider the emission of massive fields, for which the interplay between the effective mass and localized deformations may lead to qualitatively different features in the emission spectrum. Another natural extension would be to consider rotating black holes, where the coupling between rotation, angular momentum, and the location of the deformation could modify the relative importance of near-horizon and far-zone effects. Finally, one could move beyond Gaussian profiles and investigate more realistic matter distributions and their interactions with the emitted radiation.

Throughout this work, we have restricted our analysis to test fields, keeping the treatment as theory-agnostic as possible. Extending the analysis to gravitational perturbations would require specifying the underlying gravitational theory and the energy-momentum distribution responsible for the deformations. Nevertheless, such an extension would provide an interesting avenue for investigating whether the qualitative behavior identified here also persists in the gravitational sector.

%----------------
\ack
%----------------
The author would like to thank the organizers of RAGtime 28 for giving him the opportunity to present this work, and acknowledges the support of the Research Centre for Theoretical Physics and Astrophysics of the Institute of Physics at the Silesian University in Opava.

\bibliography{references}
\end{document}